\pdfoutput=1
\documentclass[fleqn,10pt]{wlscirep}
\usepackage[utf8]{inputenc}
\usepackage[T1]{fontenc}
\DeclareUnicodeCharacter{00B0}{\ensuremath{^\circ}}

\usepackage{setspace}
\usepackage{color}
\usepackage{multirow}
\usepackage{tikz}
\newcommand{\figsymrad}{0.35em}
\newcommand{\figsym}[1]{\tikz[baseline=-0.24em,line width=0.55pt,line cap=round]{\draw (0,0) circle (\figsymrad); #1}}
\DeclareRobustCommand{\figtimes}{\figsym{\draw (-0.52*\figsymrad,-0.52*\figsymrad) -- (0.52*\figsymrad,0.52*\figsymrad) (-0.52*\figsymrad,0.52*\figsymrad) -- (0.52*\figsymrad,-0.52*\figsymrad);}}
\DeclareRobustCommand{\figdot}{\figsym{\fill (0,0) circle (0.23*\figsymrad);}}
\DeclareRobustCommand{\figpar}{\figsym{\draw (-0.22*\figsymrad,-0.50*\figsymrad) -- (-0.22*\figsymrad,0.50*\figsymrad) (0.22*\figsymrad,-0.50*\figsymrad) -- (0.22*\figsymrad,0.50*\figsymrad);}}
\DeclareRobustCommand{\figplus}{\figsym{\draw (-0.56*\figsymrad,0) -- (0.56*\figsymrad,0) (0,-0.56*\figsymrad) -- (0,0.56*\figsymrad);}}
\AtBeginDocument{\renewcommand{\otimes}{\mathbin{\figtimes}}\renewcommand{\oplus}{\mathbin{\figplus}}}
\usepackage{caption}
\usepackage{fontsize}
\title{Spin--Lattice-Coupled Moir\'e Magnetism and Magnetic Bubble Blinking in Twisted Bilayer CrI$_3$}

\author[1,2]{Jia-Wen Li}
\author[3]{Emil Vi\~nas Bostr\"om}
\author[4,3,5]{Lede Xian}
\author[6,2,5,*]{Sheng Meng}
\author[1,2]{Xinghua Shi}
\author[7]{Wei-Hai Fang}
\author[3,8,9,*]{Angel Rubio}
\author[1,2,*]{Jin Zhang}

\affil[1]{Laboratory of Theoretical and Computational Nanoscience, National Center for Nanoscience and Technology, Chinese Academy of Sciences, Beijing 100190, China}
\affil[2]{University of Chinese Academy of Sciences, Beijing 100049, China}
\affil[3]{Max Planck Institute for the Structure and Dynamics of Matter, Luruper Chaussee 149, 22761 Hamburg, Germany}
\affil[4]{Tsientang Institute for Advanced Study, Zhejiang, China}
\affil[5]{Songshan Lake Materials Laboratory, Dongguan, Guangdong 523808, China}
\affil[6]{Beijing National Laboratory for Condensed Matter Physics, and Institute of Physics, Chinese Academy of Sciences, Beijing 100190, China}
\affil[7]{College of Chemistry, Key Laboratory of Theoretical and Computational Photochemistry of Ministry of Education, Beijing Normal University, Beijing 100875, China}
\affil[8]{Nano-Bio Spectroscopy Group, Departamento de F\'isica de Materiales, Universidad del Pa\'is Vasco, San Sebasti\'an, Spain}
\affil[9]{Initiative for Computational Catalysis, Flatiron Institute, 162 Fifth Avenue, New York, NY 10010, USA}
\affil[*]{smeng@iphy.ac.cn; angel.rubio@mpsd.mpg.de; jinzhang@nanoctr.cn}

\begin{abstract}
\normalsize
Magnetic moir\'e superlattices host diverse spin phenomena. 
 Using a magnetic machine-learning potential, we resolve self-consistent spin--lattice reconstruction, magnetic texture evolution, and finite-temperature dynamics in twisted bilayer CrI$_3$.
 Pronounced lattice reconstruction exhibits strong domain-wall bending at small twist angles as lower-energy rhombohedral domains expand into monoclinic regions.
 With increasing twist angle, the magnetic texture evolves from antiferromagnetic bubbles in a ferromagnetic background, to half-bubbles with nearly perpendicular interlayer spins at $\sim$1.8°, and ultimately to nearly parallel ferromagnetic order above $\sim$7°.
 This evolution originates from the balance between antiferromagnetic-favoring monoclinic domain size and magnetic domain-wall width, which determines whether magnetic bubbles can be accommodated.
 At finite temperature, bending-and-rebound motion of structural domain walls drives picosecond-scale magnetic bubble blinking, marked by bubble collapse and re-formation in either monolayer, while concurrent spin relaxation reciprocally intensifies this lattice motion.
 These findings extend moir\'e magnetism beyond the static limit, highlighting the central role of bidirectional spin--lattice coupling in both equilibrium textures and finite-temperature dynamics.

\end{abstract}
\begin{document}

\flushbottom
\maketitle
\thispagestyle{empty}

\newpage\section*{Introduction}

Two-dimensional van der Waals magnets provide a new platform for exploring low-dimensional magnetism~\cite{Xiao2026DimensionalCrossover,Courtin2026MonolayerFM,Tian2026MultiferroicMetal,Gong2017,Huang2017}.
 Diverse magnetic states, including magnetic skyrmions, helical order, multiferroicity, and quantum spin liquid candidates, have been reported in these systems~\cite{Ding2020SkyrmionBubbles,Wu2020NeelSkyrmions,Wu2026MonolayerSpinTextures,Song2025,Song2022,Banerjee2017,Kasahara2018}, offering promise for spintronics, nonvolatile memory, and quantum information processing~\cite{Yao2025SpinPolarization,Gibertini2019,Mak2019TwoDimensionalMagnetism}.
 Compared with bulk magnets, their magnetism is more sensitive to perturbations, such as interlayer stacking, electric fields, and strain~\cite{Chen2019,Jiang2018ElectricFieldSwitching,Huang2018,Song2019PressureStacking,Li2019PressureCrI3,Cenker2022,Li2026VSe2NanotubeVortices}.

Among these approaches, twist engineering generates continuously tunable moir\'e superlattices through periodic stacking modulation~\cite{Inbar2023,Maffione2026TwistGating}, which host varied physical phenomena~\cite{Xia2025,Guo2026,Park2026,Li2026HighChern,VanWinkle2024InterfacialPolarization,Park2025MoireTessellations,Zhang2025}. 
 In magnetic moir\'e superlattices, a range of emergent phenomena have also been reported, such as moir\'e magnetic domains and noncollinear spin textures in CrI$_3$ and CrBr$_3$~\cite{Song2021Domains,Yao2024CrBr3Moire,Xie2023Noncollinear,Wong2026SuperMoire,Sun2026HexagonalMoire}, as well as multistep magnetization switching and twist-dependent optical anisotropy in CrSBr~\cite{BoixConstant2024TwistedCrSBr,Li2025TwistedCrSBrOptics}.
 In twisted bilayer CrI$_3$ (TW-CrI$_3$), the coexistence of ferromagnetic (FM) and antiferromagnetic (AFM) phases has been observed at small twist angles, whereas FM order is recovered at larger angles~\cite{Song2021Domains,Xu2022Coexistence}, which is attributed to stacking-dependent interlayer magnetism~\cite{Li2019PressureCrI3,Song2019PressureStacking}.
 In thicker twisted CrI$_3$, periodic moir\'e~\cite{Song2021Domains}, super-moir\'e~\cite{Wong2026SuperMoire}, and noncollinear or in-plane spin textures~\cite{Xie2023Noncollinear,Sun2026HexagonalMoire} have also been observed.

Direct modeling of moir\'e magnetism by density functional theory (DFT) remains computationally prohibitive, as small-angle moir\'e superlattices typically encompass tens of thousands of atoms.
Consequently, parameterized stacking-dependent spin Hamiltonians are constructed from small cells and mapped locally onto the moir\'e superlattice~\cite{Sivadas2018Stacking,Jiang2019CrI3Stacking,Xiao2021MagnetizationTextures,Akram2021Moire}, enabling magnetic ground states to be evaluated via Landau--Lifshitz--Gilbert (LLG) dynamics or Monte Carlo simulations~\cite{Landau1935,Gilbert2004}.
 Diverse magnetic states and excitations have been predicted in TW-CrI$_3$ within such frameworks, including magnetic bubbles~\cite{Xiao2021MagnetizationTextures,Yang2023Exchange}, skyrmion lattices~\cite{Akram2021Moire,Zheng2023Skyrmions}, and topological moir\'e magnons~\cite{Kim2023Bilayer}.
 Beyond the rigid-lattice approximation, static continuum-elasticity relaxation~\cite{AlEzzi2024AtomicRelaxation} compresses the higher-energy AFM-favoring regions in TW-CrI$_3$ and reshapes the resulting noncollinear magnetic bubble states~\cite{Ye2025Relaxation}, highlighting the strong spin--lattice coupling.
 However, models relying on predefined small-cell parameterizations and decoupled static relaxation are limited in describing the coupled evolution of structure and spins during self-consistent spin--lattice relaxation and finite-temperature dynamics.
 Therefore, how spin--lattice coupling and dynamics govern magnetic textures in TW-CrI$_3$ has not been fully explored.

In this work, we investigate moir\'e lattice reconstruction, magnetic texture evolution, and coupled spin--lattice dynamics in TW-CrI$_3$ using a magnetic machine-learning potential (MMLP) developed and trained here.
 Such first-principles-trained MMLPs can efficiently capture the coupled atomic-and-spin potential energy surface at near-DFT accuracy~\cite{Eckhoff2021MagneticHDNNP,Novikov2022MagneticMTP,Rinaldi2024MagneticACE,Yang2024DeepSPIN,Yuan2024MagNet,Xu2025SpinInformed,Yu2024SpinGNNpp,Zhu2025MoireNiI2}, as recently demonstrated for twisted NiI$_2$~\cite{Zhu2025MoireNiI2} and rigid TW-CrI$_3$~\cite{Yuan2024MagNet}.
 During spin--lattice relaxation, higher-energy stacking regions are compressed while lower-energy rhombohedral ($R$) and monoclinic ($M$) regions expand into distinct domains separated by domain walls (DWs).
 At small twist angles, pronounced structural DW bending is revealed as the lowest-energy $R$ domains extend into the neighboring $M$ domains.
 Under coupled spin--lattice relaxation, magnetic bubbles with AFM $M$ domains in an FM background are stabilized below 1.8°.
 Above 1.8°, they are replaced by canted half-bubbles with nearly perpendicular interlayer spins in the $M$ domains, and nearly uniform FM order is approached above 7°.
 Geometrically, this evolution is governed by the lateral size of the AFM-favoring $M$ domains relative to twice the width of a magnetic domain wall (MDW).
 As these domains shrink with the moir\'e period, their lateral size falls below this threshold above 1.8°, so full magnetic bubbles can no longer be accommodated.
 Energetically, this length-scale criterion reflects the competition between the interlayer AFM coupling gain in each $M$ domain and the intralayer FM coupling cost of its MDW.
 At finite temperature, bending and rebound of the $R$--$M$ DWs repeatedly modulate the width of the AFM-favoring $M$ domains, producing picosecond-scale magnetic bubble blinking accompanied by collapse and re-formation in the upper or lower layer.
 Reciprocally, concurrent spin relaxation intensifies this structural DW motion.
 These results highlight the role of bidirectional spin--lattice coupling and soft structural DWs in both equilibrium textures and finite-temperature evolution, extending studies of moir\'e magnetism beyond the static limit and providing a dynamical perspective on twisted magnets.

\section*{Results}
\subsection*{Lattice reconstruction and domain-wall bending}

\begin{figure}[hbpt]
	\centering
	\includegraphics[width=0.99\columnwidth]{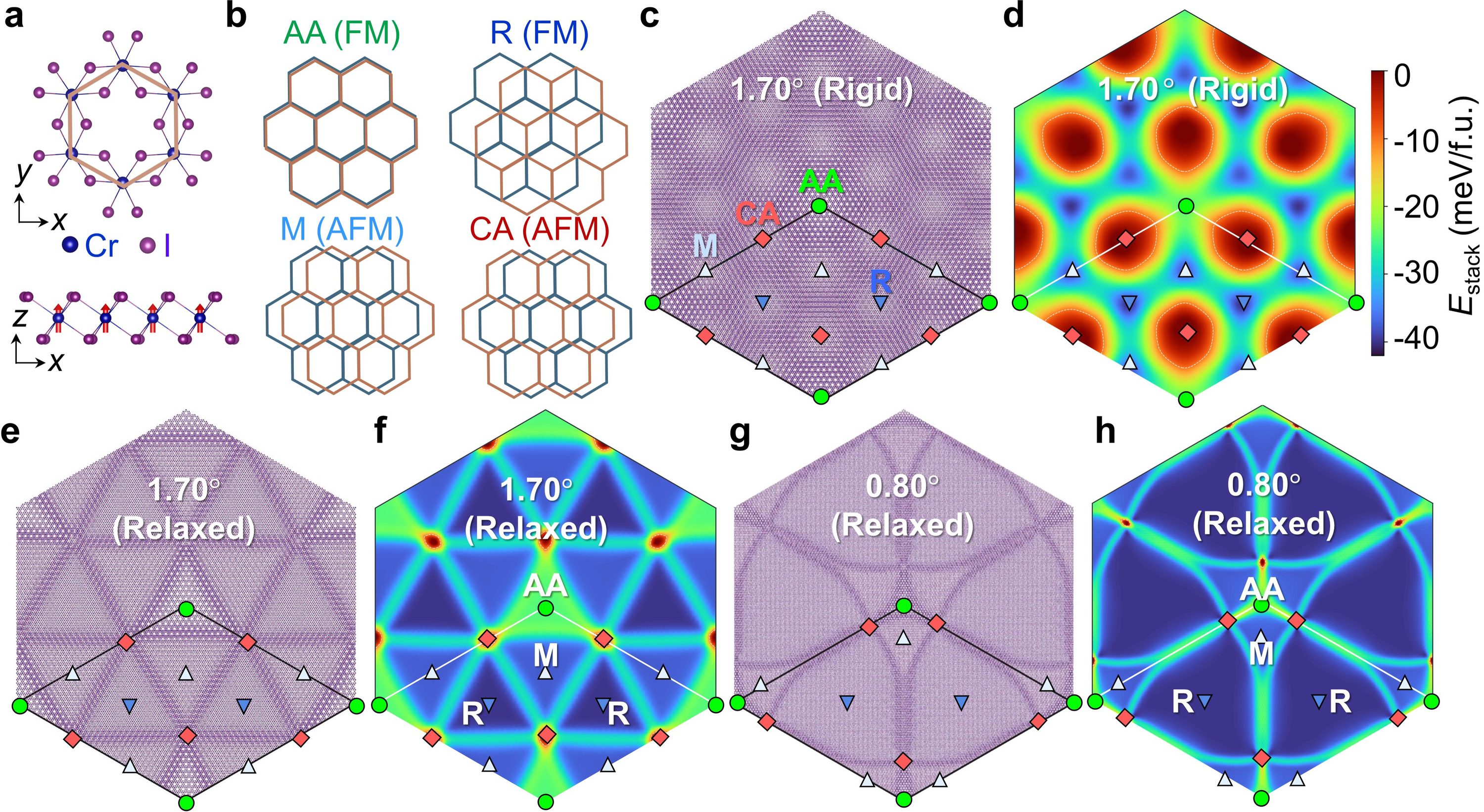}
	\caption{
		\textbf{Lattice reconstruction in twisted bilayer CrI$_3$.}
		\textbf{(a)} Crystal structure of monolayer CrI$_3$.
		\textbf{(b)} Representative bilayer stackings, with ferromagnetic (FM) interlayer coupling favored in AA and rhombohedral ($R$) stackings and antiferromagnetic (AFM) interlayer coupling favored in monoclinic ($M$) and CA stackings.
		\textbf{(c,d)} Atomic structure and local stacking-energy ($E_{\rm stack}$) map of the rigid 1.70° bilayer, with $E_{\rm stack}$ obtained from the density functional theory (DFT) sliding-energy surface.
		\textbf{(e,f)} Atomic structure and $E_{\rm stack}$ map of the 1.70° bilayer relaxed using our magnetic machine-learning potential (MMLP), showing strong reconstruction with expanded lower-energy $R$ and $M$ domains and compressed higher-energy stacking regions.
		\textbf{(g,h)} Atomic structure and $E_{\rm stack}$ map of the relaxed 0.80° bilayer, exhibiting stronger reconstruction and pronounced $R$--$M$ domain-wall (DW) bending into the $M$ domains driven by $R$-domain expansion.
	}
	\label{fig:structure}
\end{figure}

Monolayer CrI$_3$ consists of a honeycomb lattice of Cr atoms between two I layers and exhibits FM order with an out-of-plane easy axis~\cite{Huang2017}, as shown in Figure~\ref{fig:structure}(a).
For the bilayer registries depicted in Fig.~\ref{fig:structure}(B), FM interlayer coupling is favored in the AA and $R$ stackings, whereas AFM coupling is favored in the $M$ and CA stackings, as indicated by DFT calculations in agreement with experiments and previous calculations~\cite{Song2019PressureStacking,Li2019PressureCrI3,Sivadas2018Stacking,Jiang2019CrI3Stacking}.
The stacking energies $E_{\rm stack}$ of the AA, $M$, and $R$ registries are approximately $25$, $38$, and $40~\mathrm{meV}$ per CrI$_3$ formula unit (f.u.) lower than that of CA, respectively.
For the resulting ground-state $R$-stacked bilayer, the DFT-relaxed in-plane lattice constant of $7.00~\text{\AA}$ and Cr--Cr interlayer separation of $6.74~\text{\AA}$ agree well with experimental measurements~\cite{McGuire2015Crystal}, while the interlayer binding energy of $144.8~\mathrm{meV/f.u.}$ is consistent with previous theoretical studies~\cite{Staros2022CrI3}.
Details are provided in the Methods section and Supplementary Note~1.

Twisting two CrI$_3$ monolayers creates a periodic moir\'e superlattice whose local registry samples AA, $R$, $M$, and CA stackings, as illustrated for the rigid 1.70° bilayer in Fig.~\ref{fig:structure}(c).
 Mapping the DFT sliding-energy surface onto this rigid geometry yields the spatial distribution of $E_{\rm stack}$ displayed in Fig.~\ref{fig:structure}(d).
 Across the moir\'e cell, $E_{\rm stack}$ forms a periodic landscape composed of broad higher-energy CA and AA patches alongside lower-energy $R$ and $M$ regions.

To investigate TW-CrI$_3$, a time-reversal- and $E(3)$-equivariant MMLP was developed and trained on constrained-spin noncollinear DFT data with spin--orbit coupling~\cite{Ma2015ConstrainedDFT}, sampling diverse bilayer stacking registries, atomic perturbations, and spin configurations.
 Atomic and transverse magnetic forces are evaluated directly as derivatives of the predicted energy.
 The trained MMLP achieves mean absolute errors of $0.117~\mathrm{meV/atom}$ for energy, $7.15~\mathrm{meV}\,\text{\AA}^{-1}$ for atomic forces, and $1.073~\mathrm{meV}$ for transverse magnetic forces, while reproducing fixed-geometry magnetic energy differences with an error of $0.098~\mathrm{meV/atom}$ ($0.046~\mathrm{meV/atom}$ for AFM--FM pairs).
 The sliding-energy surfaces, interlayer magnetic energy differences, and in-plane elastic constants are well captured by the MMLP, while the predicted magnetic coupling constants for the $R$, $M$, and AA stackings agree well with DFT in both sign and magnitude, and the out-of-plane easy-axis anisotropy is consistently captured.
 Details on the model architecture and dataset preparation are provided in the Methods section, and the magnetic-parameter and elastic-constant validation results are given in Supplementary Note~2.

Using the trained MMLP, coupled spin--lattice relaxation was performed for TW-CrI$_3$ from multiple magnetic configurations, and the most stable structures are examined below.
 The higher-energy stacking regions at 1.70° (moir\'e period $24~\mathrm{nm}$, $18256$ atoms) are compressed toward the DW junctions, while the lower-energy $R$ and $M$ regions expand into distinct domains with nearly straight $R$--$M$ DWs, as illustrated in Fig.~\ref{fig:structure}(e,f).
 Upon decreasing the twist angle to 0.80° (moir\'e period $51~\mathrm{nm}$, $82672$ atoms), pronounced DW bending emerges as the lowest-energy $R$ domains extend into and compress the neighboring $M$ domains, as displayed in Fig.~\ref{fig:structure}(g,h).

To explain the enhanced DW bending at smaller twist angles, a simplified two-domain model is constructed in which an $R$--$M$ DW of line energy density $\gamma$, pinned at two junctions separated by $d$, separates $M$ and $R$ domains with stacking-energy densities $e_M$ and $e_R$ ($\Delta e = e_M - e_R > 0$).
 With $x$ measured along the line joining the junctions and $y(x)$ denoting the transverse displacement into the higher-energy $M$ region ($y(0) = y(d) = 0$ and $y' = \mathrm{d}y/\mathrm{d}x$), minimizing the energy change $\Delta E[y] = \int_0^d [\gamma(\sqrt{1 + y'^2} - 1) - \Delta e\,y]\,\mathrm{d}x$ via the Euler--Lagrange equation $\mathrm{d}[\gamma y'/\sqrt{1 + y'^2}]/\mathrm{d}x + \Delta e = 0$ yields a circular arc of curvature radius $R_c = \gamma/\Delta e$.
 The resulting arch height is $h = R_c - \sqrt{R_c^2 - d^2/4}$, so the relative bowing $h/d = d/[4(R_c + \sqrt{R_c^2 - d^2/4})]$ increases monotonically with $d/R_c$ for $d \le 2R_c$.
 Because $R_c$ is set by the intrinsic material parameters $\gamma$ and $\Delta e$ whereas $d$ scales with the moir\'e period $a/[2\sin(\theta/2)]$ ($\propto 1/\theta$ at small angles, where $a$ is the monolayer lattice constant), $h/d$ increases as $\theta$ decreases, thereby accounting for the stronger DW bending in the relaxed structures.
 In contrast, near 60°, adjacent triangular domains are symmetry-equivalent ($\Delta e = 0$), and six domains meet at junctions connected by nearly straight DWs, as presented in Supplementary Note~3.

Lattice reconstruction is strongly affected by the magnetic order.
 FM order broadens the FM-favoring $R$ domains, whereas interlayer AFM order expands the AFM-favoring $M$ domains and reverses the DW bending in Fig.~\ref{fig:structure}(g,h).
 However, the AFM-relaxed states remain higher in energy than the FM-relaxed ones.
 Alternating spin--lattice relaxation starting from the FM-relaxed lattices preserves the stacking pattern and further lowers the energy.
 Relaxation details, magnetic-order comparisons, and relaxed structures across 0.778°--21.787° and 38.213°--59.222° are provided in the Methods section and Supplementary Note~3.

\subsection*{Twist-angle-dependent magnetic texture}

\begin{figure}[hbpt]
	\centering
	\includegraphics[width=0.99\columnwidth]{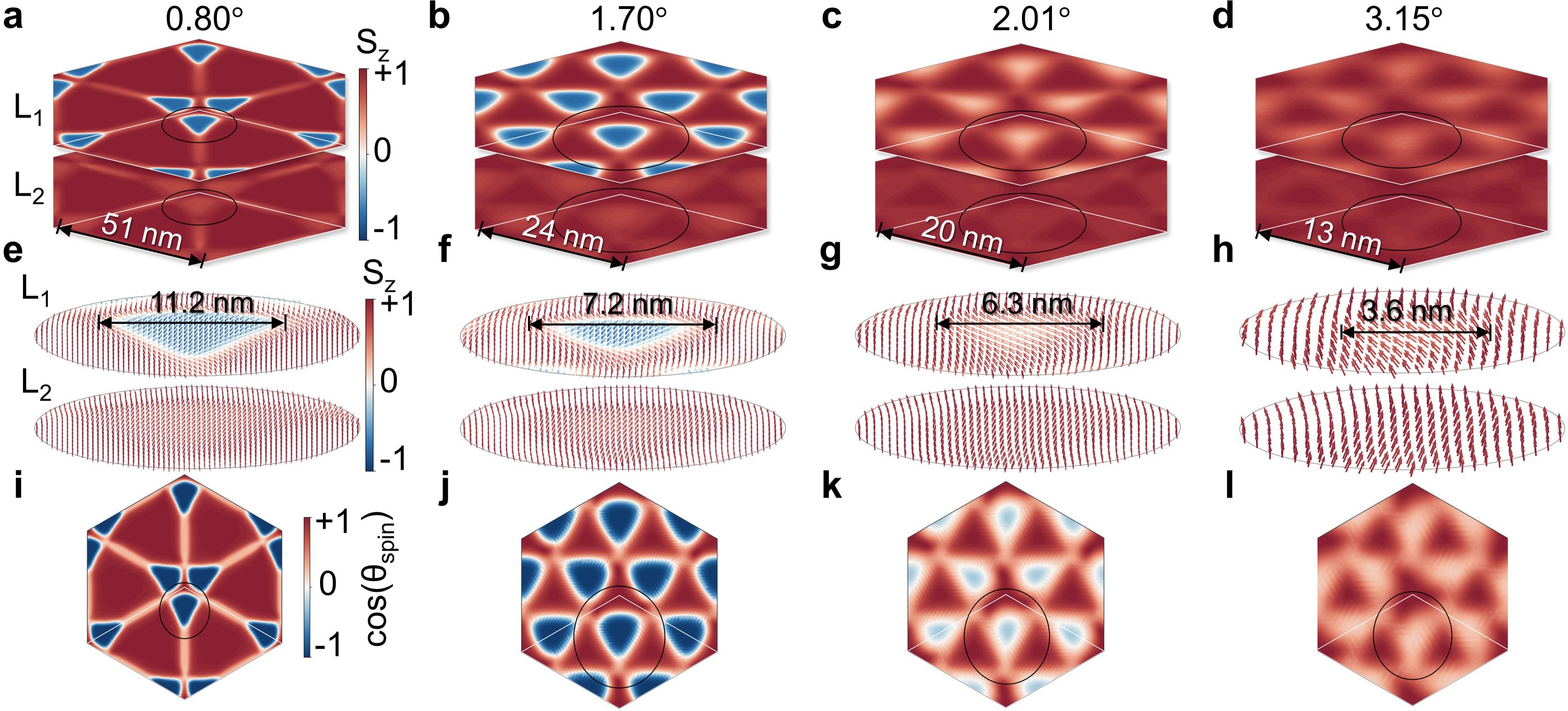}
	\caption{
		\textbf{Twist-angle-dependent moir\'e magnetic configurations obtained from spin--lattice relaxation using the MMLP.}
		\textbf{(a--d)} Out-of-plane component $S_z$ of normalized Cr spins in the upper (L1) and lower (L2) layers at 0.80°, 1.70°, 2.01°, and 3.15°.
		Reversed spin-down magnetic bubbles form in L1 at the $M$ domains for 0.80° and 1.70° while L2 stays predominantly spin-up, whereas full spin reversal is suppressed at larger twist angles.
		\textbf{(e--h)} Magnified views of the spin orientations within the circled regions of \textbf{(a--d)}, showing the evolution from full spin reversal with smooth magnetic domain walls (MDWs) to opposite in-plane canting.
		\textbf{(i--l)} Spatial maps of the local interlayer spin-angle cosine, where parallel, perpendicular, and antiparallel alignments are represented by red, white, and blue, respectively.
		With increasing twist angle, the antiparallel magnetic bubbles are replaced by nearly perpendicular canted half-bubbles at 2.01°, and only a weak spin modulation within a nearly parallel background remains at 3.15°.
	}
	\label{fig:textures}
\end{figure}

Next, the magnetic textures in these relaxed moir\'e superlattices are investigated.
 As shown in Fig.~\ref{fig:textures}(a,i), at 0.80°, the upper layer (L1) is predominantly spin-up ($+z$) except for three reversed spin-down magnetic bubbles at the AFM-favoring $M$ domains [Fig.~\ref{fig:structure}(h)], whereas the lower layer (L2) remains predominantly spin-up, forming isolated islands of nearly antiparallel interlayer alignment within a parallel background.
 As seen in the magnified view of Fig.~\ref{fig:textures}(e), a single bubble is approximately $11.2~\mathrm{nm}$ wide.
 Across the MDW, the L1 spins vary smoothly between the $+z$ background and the reversed interior, while the L2 spins cant slightly with opposite in-plane components.
 Such magnetic bubbles arise from the competition between interlayer AFM coupling and intralayer FM coupling in the $M$ domains.
 Interlayer AFM coupling favors antiparallel spin alignment between the layers, whereas intralayer FM coupling resists sharp spin variations within each layer.
 Their balance thus yields magnetic bubbles with an inner AFM region enclosed by a smooth MDW.

 The magnetic texture evolves strongly with increasing twist angle.
 At 1.70°, full magnetic bubbles persist with a width of approximately $7.2~\mathrm{nm}$ and occupy a larger area fraction of the moir\'e cell because of weaker structural DW bending, as shown in Fig.~\ref{fig:textures}(b,f,j).
 At 2.01°, with a smaller moir\'e period of approximately $20~\mathrm{nm}$, complete spin reversal is replaced by nearly perpendicular interlayer spin alignment, as depicted in Fig.~\ref{fig:textures}(c,g,k).
 As the $M$-domain width shrinks to approximately $6.3~\mathrm{nm}$, the spins transition from full reversal to strong canting with opposite in-plane components, forming a canted half-bubble with an interlayer angle near 90°~\cite{Ye2025Relaxation}.
 At 3.15°, the moir\'e period decreases further to approximately $13~\mathrm{nm}$, leaving only a weak spin modulation spanning approximately $3.6~\mathrm{nm}$ with interlayer angles below 90°, as shown in Fig.~\ref{fig:textures}(d,h,l).
 Because forming a full magnetic bubble in narrower $M$ domains incurs a high intralayer FM coupling cost, opposite in-plane canting is favored to lower the interlayer coupling energy while keeping intralayer spin variations smooth.
 By contrast, in unrelaxed rigid superlattices, magnetic bubbles form readily because the AFM-favoring domains remain broad across the moir\'e cell.
 Spin-annealing searches from multiple initial spin configurations identify no distinct texture with lower energy, supporting these states as the lowest-energy configurations.
 The magnetic textures across twist angles from 0.797° to 7.341°, the unrelaxed structures, and the spin-annealing results are provided in Supplementary Notes~4--6.

\begin{figure}[hbpt]
	\centering
	\includegraphics[width=0.59\columnwidth]{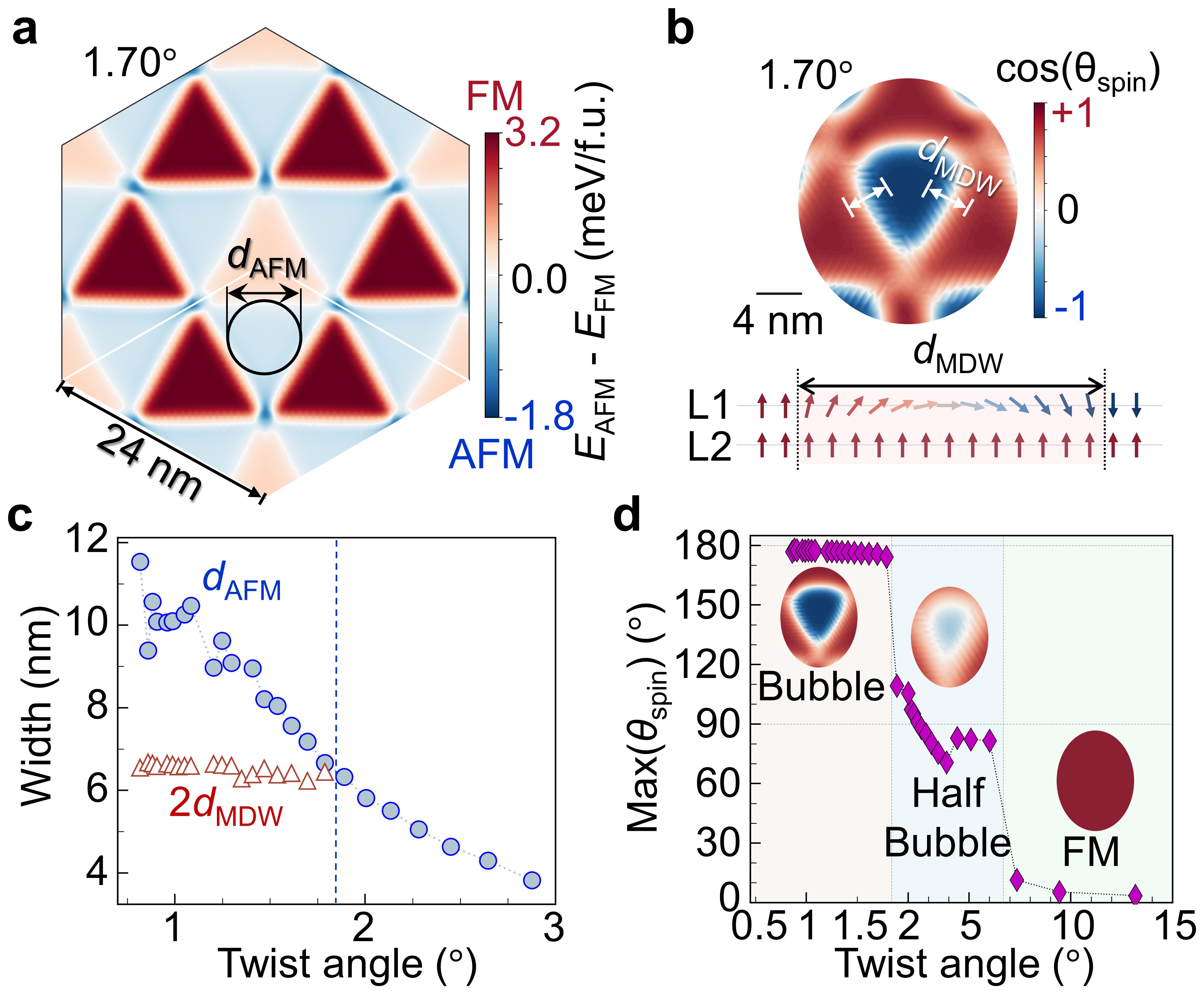}
	\caption{
		\textbf{Twist-angle-controlled length scale and magnetic configurations.}
		\textbf{(a)} DFT-mapped spatial distribution of $E_{\rm AFM}-E_{\rm FM}$ at 1.70°, showing the largest inscribed circle of diameter $d_{\rm AFM}$ in the AFM-favoring region.
		\textbf{(b)} Corresponding $\cos\theta_{\rm spin}$ map and schematic spin profile across L1 and L2, with the MDW width $d_{\rm MDW}$ (approximately $3.1~\mathrm{nm}$) indicated.
		\textbf{(c)} Twist-angle dependence of $d_{\rm AFM}$ and $2d_{\rm MDW}$, where $d_{\rm AFM}$ crosses $2d_{\rm MDW}$ near 1.8°.
		\textbf{(d)} Maximum interlayer spin angle versus twist angle, showing a full-bubble plateau near 180° below approximately 1.8°, an abrupt drop to approximately 90° (canted half-bubbles), and a decrease toward 0° (nearly parallel FM order) above approximately 7°.
		Insets show representative $\cos\theta_{\rm spin}$ maps of the three regimes.
	}
	\label{fig:widths}
\end{figure}

To understand the twist-angle dependence of this magnetic crossover, the size of the AFM-favoring domain is compared with the MDW width.
 Geometrically, a full magnetic bubble can be accommodated only when the AFM-favoring region is wider than twice the MDW width.
 Here, $d_{\rm AFM}$ is defined as the diameter of the largest inscribed circle within the DFT-mapped AFM-favoring region in Fig.~\ref{fig:widths}(a), and $d_{\rm MDW}$ is measured along the MDW normal between $\cos\theta_{\rm spin} = +0.8$ and $-0.8$ in Fig.~\ref{fig:widths}(b).
 Because the MDWs are pinned along the $R$--$M$ structural DWs where the interlayer coupling switches sign, $2d_{\rm MDW}$ is primarily governed by the structural DW width and remains nearly constant at approximately $6.2$--$6.5~\mathrm{nm}$, whereas $d_{\rm AFM}$ shrinks continuously with the moir\'e period as the twist angle increases and crosses $2d_{\rm MDW}$ near 1.8°, as shown in Fig.~\ref{fig:widths}(c).
 This geometrical picture agrees well with the calculated magnetic phase evolution in Fig.~\ref{fig:widths}(d).
Below approximately 1.8°, the maximum interlayer spin angle maintains a plateau near 180°, corresponding to full magnetic bubbles.
 Once $d_{\rm AFM}$ falls below $2d_{\rm MDW}$, this angle drops abruptly from 174° at 1.788° to 109° at 1.890°, marking the crossover to canted half-bubbles.
 Above approximately 7°, nearly parallel FM order is approached.
 These results support $d_{\rm AFM} > 2d_{\rm MDW}$ as a geometric criterion for stabilizing full magnetic bubbles.

Coupled spin--lattice relaxation was also performed for twist angles near 60°, where the expansion of symmetry-equivalent FM-favoring triangular domains compresses the higher-energy AFM-favoring regions into narrow junctions.
 Because these confined regions cannot accommodate two MDWs, no full magnetic bubbles are formed, and the local AFM coupling produces only spin canting with an interlayer spin angle reaching 85° at 58.304°.
 This behavior is consistent with the same length-scale criterion, as detailed in Supplementary Note~4.

\subsection*{Spin--lattice dynamics and magnetic bubble blinking}

\begin{figure}[hbpt]
	\centering
	\includegraphics[width=0.99\columnwidth]{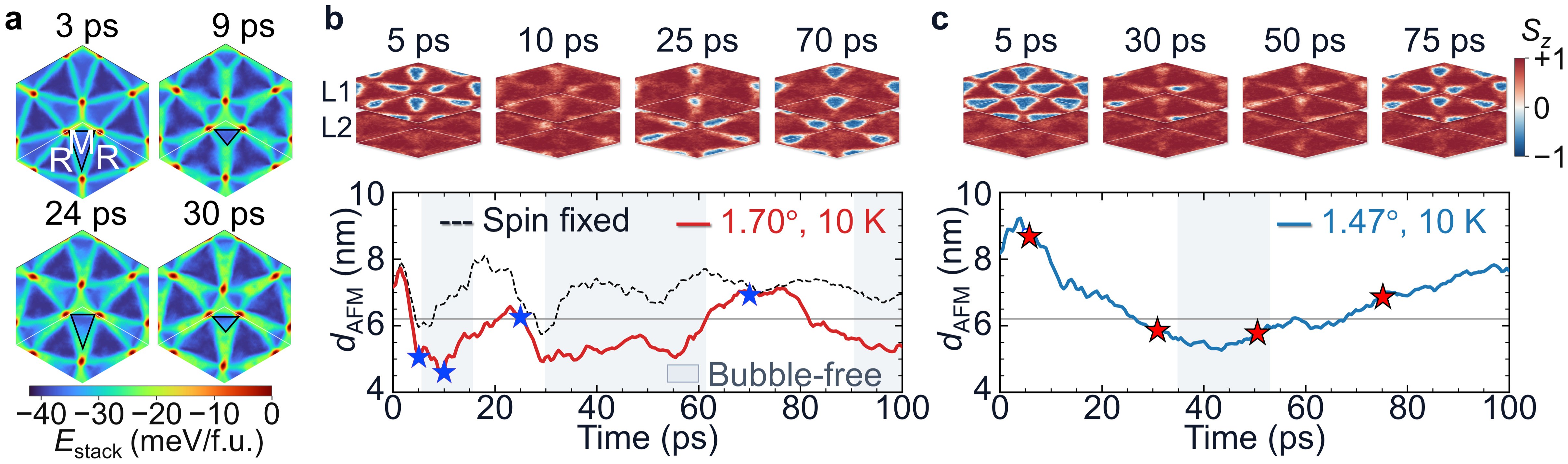}
	\caption{
		\textbf{Finite-temperature spin--lattice dynamics at $10~\mathrm{K}$.}
		\textbf{(a)} Time-resolved local $E_{\rm stack}$ maps at 1.70°, showing DW bending and rebound as neighboring $R$ domains repeatedly compress the $M$ domains.
		\textbf{(b)} Time evolution of $d_{\rm AFM}$ (averaged over the three $M$ domains) and representative bilayer $S_z$ snapshots at 1.70°.
		As structural DW bending-and-rebound motion drives $d_{\rm AFM}$ across the $2d_{\rm MDW}$ threshold in Fig.~\ref{fig:widths}, the magnetic bubbles collapse and re-form in L1 or L2.
		By contrast, the simulation with spins fixed in the magnetic ground state exhibits more regular oscillations with smaller amplitude, indicating pronounced dynamical spin--lattice coupling.
		\textbf{(c)} Corresponding evolution at 1.47°, showing slower DW oscillations that drive bubble collapse and re-formation.
	}
	\label{fig:dynamics}
\end{figure}

The finite-temperature spin--lattice dynamics of TW-CrI$_3$ are next investigated using the MMLP, combining molecular dynamics for the atoms with finite-temperature stochastic LLG dynamics for the spins~\cite{Brown1963ThermalFluctuations,Mentink2010StochasticLL}, where the Gilbert damping parameter is set to $0.02$ as used in recent studies~\cite{Park2026MoireMagneticChaos,Chen2025AbnormalChirality}.
 For the representative 1.70° superlattice at $10~\mathrm{K}$, the $R$--$M$ DWs are initially nearly straight in Fig.~\ref{fig:structure}(e,f) and remain so at $3~\mathrm{ps}$ in Fig.~\ref{fig:dynamics}(a), before undergoing pronounced bending-and-rebound motion.
 For instance, the $R$ domains expand into the $M$ domains at $9~\mathrm{ps}$, recede as the DWs straighten at $24~\mathrm{ps}$, and expand again at $30~\mathrm{ps}$.

In response to this DW motion, $d_{\rm AFM}$ in Fig.~\ref{fig:dynamics}(b) exhibits irregular, large-amplitude oscillations, where $d_{\rm AFM}$ is averaged over the three $M$ domains.
 In contrast, holding the spins fixed in the zero-temperature relaxed three-bubble state [Fig.~\ref{fig:textures}(b)] yields much more regular oscillations with smaller amplitude, pointing to pronounced dynamical spin--lattice coupling.
 With frozen spins, expansion of an FM-favoring $R$ domain into an AFM-ordered $M$ domain leaves AFM order in the newly formed $R$ stacking, reversing the local $M$--$R$ energy difference $\Delta e = e_M - e_R$ from $+1.92~\mathrm{meV/f.u.}$ ($+2.01~\mathrm{meV/f.u.}$ in MMLP) to $-1.27~\mathrm{meV/f.u.}$ ($-1.18~\mathrm{meV/f.u.}$ in MMLP) and thus suppressing further DW bending.
 When the spins evolve concurrently, the spins in the newly formed $R$ region relax toward FM order, restoring the positive $\Delta e$ and allowing larger-amplitude DW motion.

Correspondingly, the oscillations in $d_{\rm AFM}$ drive magnetic bubble blinking, as resolved by the layer-specific $S_z$ maps in Fig.~\ref{fig:dynamics}(b).
 All three initial L1 bubbles remain intact at $5~\mathrm{ps}$ but collapse completely by $10~\mathrm{ps}$ with a finite spin-response lag after $d_{\rm AFM}$ falls below the static threshold $2d_{\rm MDW}$.
 When $d_{\rm AFM}$ rebounds above $2d_{\rm MDW}$ by $25~\mathrm{ps}$, the bubbles re-form with two in L2 and one in L1, and a similar cycle recurs by $70~\mathrm{ps}$.
 In the expanding $M$ regions, spin reversal in either L1 or L2 equally satisfies the local AFM coupling.
 Consistent with this symmetry, spin annealing followed by alternating spin--lattice relaxation yields mixed-layer bubble states with energies nearly identical to that of the single-layer bubble configuration.
 This near-degeneracy allows bubbles to re-nucleate in one layer or the other after collapse on the picosecond timescale.
 By contrast, in fixed-lattice spin-only simulations at $10~\mathrm{K}$, all three bubbles persist throughout the $100~\mathrm{ps}$ trajectory, indicating that magnetic bubble blinking is driven by lattice motion.

Similar coupled DW and bubble dynamics are observed at 1.47° and $10~\mathrm{K}$, where DW motion drives bubble collapse and re-formation when $d_{\rm AFM}$ crosses $2d_{\rm MDW}$, as shown in Fig.~\ref{fig:dynamics}(c).
 Because of the larger moir\'e period, the DW oscillation is slower and bubble collapse is delayed compared with the 1.70° case.
 For 1.70° and 1.47°, similar DW and bubble dynamics are found across different random seeds and temperatures from $5$ to $30~\mathrm{K}$, and the magnetic dynamics become more pronounced at higher temperatures.
 At 1.70°, DW motion and magnetic bubble blinking persist even at $5~\mathrm{K}$, indicating that the DWs are soft and face a low energy barrier for rearrangement.
 Moreover, spin annealing yields multiple disordered magnetic textures whose energies lie very close to the relaxed states in Fig.~\ref{fig:textures}, reflecting a dense landscape of competing low-energy spin states~\cite{Park2026MoireMagneticChaos}.
 In realistic small-angle TW-CrI$_3$ samples, these soft DWs and low-energy disordered textures are readily perturbed by local twist-angle variations or strain, which may contribute to the disorder-like magnetic domain patterns observed at low temperatures~\cite{Song2021Domains}.
 Domain-resolved evolutions of local $d_{\rm AFM}$ and layer-specific reversed-spin counts across all three $M$ domains (M1--M3), along with all additional trajectories, are provided in Supplementary Note~7 (Supplementary Figs.~17--38).

 \section*{Discussion}
The lattice reconstruction, magnetic textures, and finite-temperature spin--lattice dynamics in TW-CrI$_3$ have been investigated with an MMLP.
 Lattice reconstruction compresses higher-energy stackings and expands lower-energy $R$ and $M$ domains, driving $R$--$M$ DW bending into the $M$ domains.
 This structural DW bending intensifies at smaller twist angles, consistent with a two-domain model.
 With increasing twist angle from near 0°, coupled spin--lattice relaxation stabilizes full AFM bubbles in an FM background, which evolve into canted half-bubbles near 1.8° and approach nearly parallel FM order above approximately 7°.
 This crossover is governed by the geometric criterion $d_{\rm AFM} > 2d_{\rm MDW}$, below which the shrinking AFM-favoring $M$ domains suppress full spin reversal in favor of opposite in-plane canting.
 At finite temperature, bending and rebound of the $R$--$M$ DWs repeatedly drive $d_{\rm AFM}$ across $2d_{\rm MDW}$, giving rise to picosecond-scale magnetic bubble blinking with collapse and re-formation in either monolayer.
 Fixed-lattice and fixed-spin controls further highlight bidirectional coupling, where lattice motion drives bubble dynamics, whereas concurrent spin relaxation produces larger-amplitude and less regular structural DW oscillations.
 More broadly, in moir\'e magnets with stacking-dependent interlayer coupling and soft stacking DWs, comparing the thermally modulated domain size against the MDW width helps distinguish static magnetic bubbles from dynamically fluctuating regimes.
 These results show the importance of spin--lattice coupling and finite-temperature dynamics in shaping moir\'e magnetism.

\section*{Methods}

\subsection*{Density functional theory calculations and dataset preparation}

DFT calculations were performed in VASP~\cite{Kresse1996} with the projector-augmented-wave method~\cite{Bloechl1994a}, Perdew--Burke--Ernzerhof functional~\cite{Perdew1996}, zero-damping DFT-D3 van der Waals correction~\cite{Grimme2010}, spin--orbit coupling, a 600~eV plane-wave cutoff, and a Hubbard correction ($U_{\mathrm{eff}}=4$~eV) on Cr $3d$ states~\cite{Dudarev1998}.
Cr spin directions were constrained by a quadratic penalty~\cite{Ma2015ConstrainedDFT} (penalty weight $\lambda_{\mathrm{pen}}=5$, Wigner--Seitz radii of $1.3$~\AA{} for Cr and $1.0$~\AA{} for I), with the penalty energy subtracted from the total energy.
Structural relaxations used convergence criteria of $10^{-6}$~eV for energy and $10^{-2}$~eV\,\AA$^{-1}$ for forces.

To build the dataset, 72 bilayer stackings were generated on a $6\times6$ in-plane shift grid at 0° and 60°, and each 32-atom $2\times1\times1$ supercell was perturbed with uniform in-plane biaxial strains ($-3\%$ to $+3\%$), interlayer separation shifts ($-0.50$ to $+0.80$~\AA), and random atomic displacements (up to 0.60~\AA) to yield 720 geometries.
Each geometry was evaluated on a $\Gamma$-centered $2\times3\times1$ $k$-point mesh at an energy convergence threshold of $10^{-7}$~eV for five spin configurations: $z$-aligned FM, $z$-aligned interlayer AFM, and three random spin orientations (4:1 train/validation split, yielding 2880 training and 720 validation configurations).

\subsection*{MMLP architecture and training}

\begin{figure}[hbpt]
	\centering
	\includegraphics[width=0.99\columnwidth]{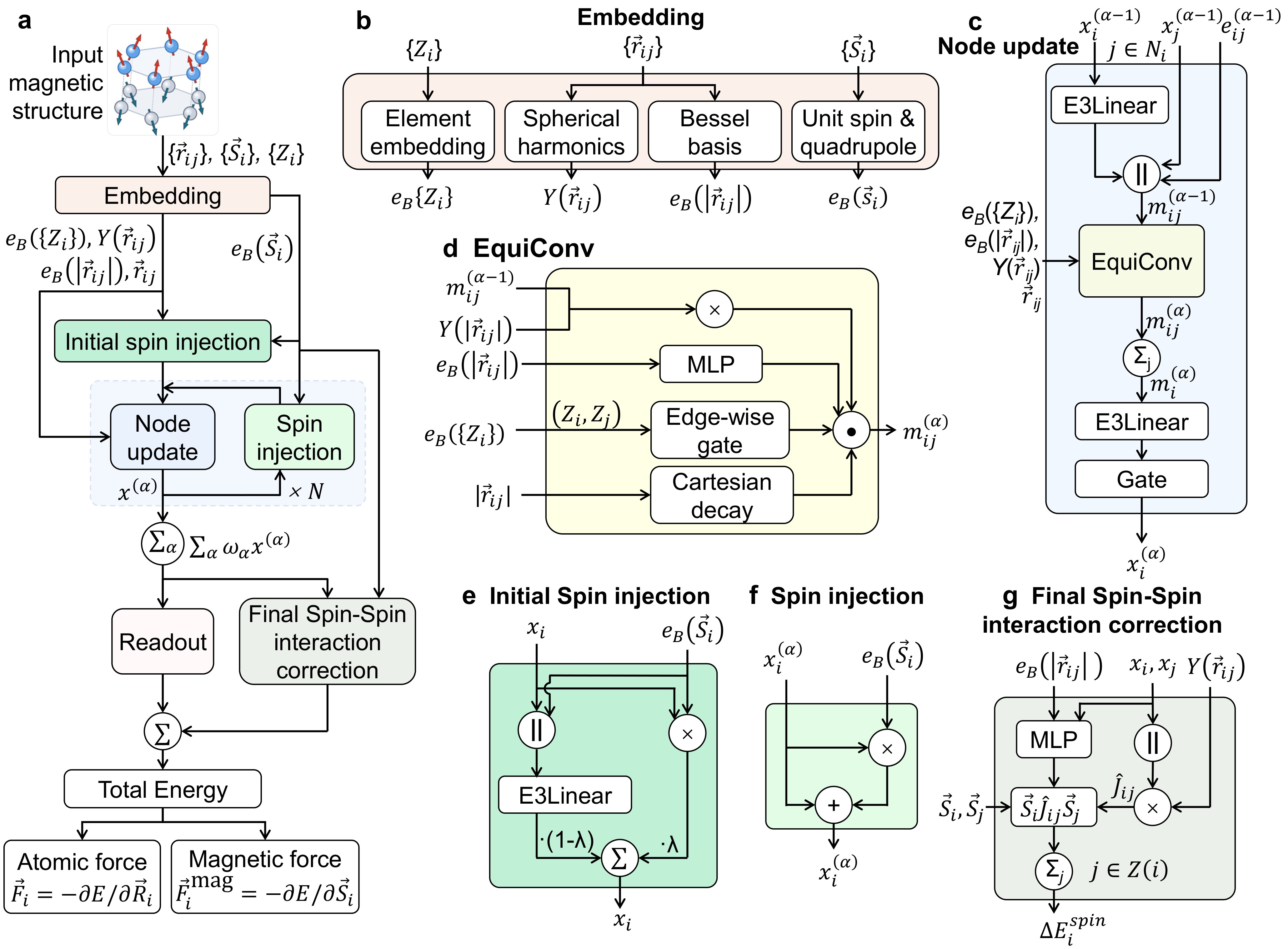}
	\caption{
		\textbf{Architecture of the MMLP with spatial and time-reversal equivariance.}
		\textbf{(a)} Overview of the network architecture predicting the total energy, atomic forces, and magnetic forces from atomic species, relative atomic positions, and normalized Cr spins.
		\textbf{(b)} Embedding of atomic species, bond geometry, and Cr spins.
		\textbf{(c)} Node update block.
		\textbf{(d)} Equivariant convolution block.
		\textbf{(e)} Initial spin injection block with a weighted residual connection.
		\textbf{(f)} Layerwise spin injection block with a residual tensor-product connection.
		\textbf{(g)} Spin--spin interaction correction based on a learned environment-dependent $3\times3$ exchange tensor.
		The symbols \figtimes{}, \figdot{}, \figpar{}, and \figplus{} denote tensor products (or bilinear contraction in \textbf{(g)}), elementwise weighting, feature concatenation, and residual addition, respectively.
		Here, $N$ is the number of message-passing layers, and $\sum_j$ sums over neighboring atoms within the corresponding cutoff ($j\in N_i$ in \textbf{(c)} and $j\in Z(i)$ for neighboring Cr atoms in \textbf{(g))}.
	}
	\label{fig:architecture}
\end{figure}

The architecture of the MMLP is shown in Fig.~\ref{fig:architecture}.
Following the time-reversal-equivariant neural network potential framework~\cite{Yu2024SpinGNNpp,Zhu2025MoireNiI2}, the model enforces spatial $E(3)$ and time-reversal equivariance, predicting the total energy from atomic species, relative atomic positions, and normalized Cr spins $\vec{S}_i$ (represented as time-reversal-odd axial vectors) while preserving global spin-reversal invariance.
Atomic and magnetic forces are obtained as the negative gradients of the total energy, with the magnetic forces projected onto the tangent plane perpendicular to $\vec{S}_i$ to maintain fixed spin magnitudes.

Atomic numbers $Z_i$ are one-hot encoded, whereas relative positions $\vec{r}_{ij}$ and spins $\vec{S}_i$ take irreducible representations (irreps) $1oe$ and $1eo$, respectively, labeled by $\ell pt$ (angular degree $\ell$, spatial parity $p\in\{e,o\}$, and time-reversal parity $t\in\{e,o\}$).
Local spin embeddings $e_B(\vec{S}_i)=\vec{S}_i\mathbin{\figpar}[\vec{S}_i\otimes\vec{S}_i]_{2ee}$ (where \figpar{} denotes concatenation and $\otimes$ denotes equivariant tensor product) and pairwise edge spin features $\vec{S}_i\otimes\vec{S}_j$ ($0ee$, $1ee$, and $2ee$) are incorporated into the graph.
Node features are initialized as $x_i^{(0)}=(1-\lambda)x_i^{\rm emb}+\lambda\mathcal{T}(x_i^{\rm emb}\otimes e_B(\vec{S}_i))$ and updated over four message-passing layers with residual spin reinjection $x_i^{(\alpha)}=\tilde{x}_i^{(\alpha)}+\tilde{x}_i^{(\alpha)}\otimes e_B(\vec{S}_i)$, where $x_i^{\rm emb}$ is the initial atomic embedding, $\tilde{x}_i^{(\alpha)}$ denotes the post-message-passing node features, $\lambda$ is a trainable weight, and $\mathcal{T}$ is an equivariant linear map.
The total energy is $E=\sum_i(\sum_\alpha\omega_\alpha E_i^{(\alpha)}+\Delta E_i^{\rm spin})$, combining layer-wise $0ee$ readouts $E_i^{(\alpha)}$ (weighted by trainable $\omega_\alpha$) with the learned Cr--Cr spin--spin correction $\Delta E_i^{\rm spin}=\sum_{j\in\mathcal{N}_i^{\rm spin}}\vec{S}_i^{\,T}\hat{J}_{ij}\vec{S}_j$, where $\hat{J}_{ij}$ is an environment-dependent $3\times3$ exchange tensor and $\mathcal{N}_i^{\rm spin}$ denotes neighboring Cr atoms within the spin-pair cutoff.

For bilayer CrI$_3$, the network employed a 32-channel $0ee$ species embedding, cutoff radii of 7 and 9~\AA{} for message passing (up to 100 neighbors) and Cr--Cr spin--spin interactions, 30 radial Bessel functions, and spherical harmonics up to $\ell=2$.
The hidden node irreps were $30\times 0ee \oplus 5\times 0oe \oplus 5\times 0oo \oplus 5\times 0eo \oplus 5\times 1oe \oplus 5\times 1ee \oplus 5\times 1eo \oplus 2\times 2ee$, while the hidden edge irreps shared the same channels except omitting $5\times 0eo$.
The model was trained by minimizing a weighted sum of normalized mean absolute errors, $
	\mathcal{L}=\mathcal{L}_E+\mathcal{L}_F+0.005\mathcal{L}_{\mathrm{MF}}
	+0.1\mathcal{L}_{\mathrm{FM}}+6.0\mathcal{L}_{\mathrm{AFM-FM}}
	+0.2\mathcal{L}_{\mathrm{Rnd-FM}},$ where each term is normalized by its training-set standard deviation: $\mathcal{L}_E$ and $\mathcal{L}_{\mathrm{FM}}$ are per-atom energy errors over all configurations and the FM subset, $\mathcal{L}_F$ and $\mathcal{L}_{\mathrm{MF}}$ are atomic- and tangent-plane magnetic-force errors, and $\mathcal{L}_{\mathrm{AFM-FM}}$ and $\mathcal{L}_{\mathrm{Rnd-FM}}$ are fixed-geometry energy-difference errors relative to FM.
Optimization used Adam~\cite{Kingma2015Adam} with an initial learning rate of $6\times10^{-3}$ and weight decay of $10^{-6}$, paired with a reduce-on-plateau scheduler that halved the learning rate based on the validation loss until termination at $10^{-6}$. All MMLP training, zero-temperature spin--lattice relaxations, and finite-temperature spin--lattice dynamics simulations were performed on a single NVIDIA GeForce RTX 5090 GPU.

\subsection*{Spin--lattice relaxation and finite-temperature dynamics using MMLP}

Commensurate twisted bilayer CrI$_3$ moir\'e superlattices were constructed from the DFT-relaxed $R$-stacked bilayer unit cell (in-plane lattice constant $a=7.047$~\AA{}, Cr--Cr interlayer separation $6.75$~\AA{}, 16 atoms per bilayer unit cell) using consecutive integers $(m,n)$ with $m=n+1$.
For each $(m,n)$, the twist deviation $\delta$ satisfies $\cos\delta=(m^2+4mn+n^2)/[2(m^2+mn+n^2)]$, generating commensurate supercells of period $L=a\sqrt{m^2+mn+n^2}$ and total atom count $N=16(m^2+mn+n^2)$ for both the near-0° ($\theta=\delta$) and near-60° ($\theta=60^\circ-\delta$) branches.
The two expanded monolayers were rotated accordingly, combined with an out-of-plane vacuum region of 25~\AA{}, and simulated under in-plane periodic boundary conditions.

For spin--lattice relaxation, the spin and lattice degrees of freedom were optimized alternately using zero-temperature LLG dynamics~\cite{Gilbert2004} (5~fs time step, Gilbert damping of $1.0$~\cite{Yang2024MoireSpinTextures}, Cr magnetic moment of $3.0~\mu_{\mathrm{B}}$, and $g=2.0$ with gyromagnetic ratio $\gamma_g = g\mu_{\mathrm{B}}/\hbar$) and a limited-memory quasi-Newton method with a line search~\cite{Liu1989}, respectively.
Convergence was achieved when the maximum atomic force and the maximum and root-mean-square tangent-plane magnetic forces on Cr simultaneously fell below 0.005~eV\,\AA$^{-1}$ and 0.03~meV.

For finite-temperature spin--lattice dynamics, the spin and lattice degrees of freedom were evolved concurrently in the canonical ($NVT$) ensemble within the Atomic Simulation Environment~\cite{HjorthLarsen2017}, with a stochastic LLG Gilbert damping of $0.02$~\cite{Park2026MoireMagneticChaos,Chen2025AbnormalChirality}.
Trajectories at 1.470° and 1.696° (5--30~K) were initialized from zero-temperature spin--lattice-relaxed single moir\'e supercells.
The atomic temperature was controlled by a Nos\'e--Hoover chain thermostat~\cite{Nose1984,Martyna1992NHC} (20~fs time constant), ramped from 1.0~K over the first 0.5~ps and held constant thereafter.
The coupled equations of motion were integrated using a 1~fs symmetric splitting scheme, with zero-mean Gaussian thermal magnetic fields satisfying the fluctuation--dissipation relation~\cite{Brown1963ThermalFluctuations,Mentink2010StochasticLL}.

\section*{Data availability}
The data supporting the findings of this study will be made publicly available in an open repository upon publication, and are available from the corresponding authors upon reasonable request during peer review.

\section*{Code availability}
The code used in this study will be made publicly available in an open repository upon publication, and are available from the corresponding authors upon reasonable request during peer review.

\section*{Acknowledgements}
Jin Zhang acknowledges start-up support from the National Center for Nanoscience and Technology and funding from the National Natural Science Foundation of China (Grant No. 12574255).
 Jia-Wen Li acknowledges support from the Postdoctoral Fellowship Program (Grade C) of the China Postdoctoral Science Foundation (Grant No. GZC20261824).
 Xinghua Shi was supported by the National Key R\&D Program of China (Grant No. 2022YFA1203200) and the National Natural Science Foundation of China (Grant No. 12125202).
 Sheng Meng acknowledges support from the Chinese Academy of Sciences (Grant No. YSBR-047) and the National Natural Science Foundation of China (Grant No. 12450401).

\section*{Author contributions}
Jia-Wen Li and Jin Zhang conceived the original ideas, and Jin Zhang supervised the work.
Jia-Wen Li performed the first-principles calculations, code development, and data analysis, and drafted the manuscript.
Jia-Wen Li and Jin Zhang analyzed and discussed the results in detail.
Sheng Meng and Angel Rubio contributed to the scientific discussions and provided research support.
All authors participated in reviewing and editing the manuscript.

\section*{Competing interests}
The authors declare no competing interests.

\end{document}